\documentclass{aa}
\usepackage{graphicx}
\usepackage[varg]{txfonts}
\usepackage{natbib}
\bibpunct{(}{)}{;}{a}{}{,}
\usepackage{array}
\usepackage{xspace}
\usepackage{lscape}
\usepackage{url}
\usepackage{arydshln}
\usepackage[hyperfootnotes=false, linktocpage=true, breaklinks=true, colorlinks=true, linkcolor=blue, citecolor=blue, urlcolor=blue]{hyperref}
\usepackage[all]{hypcap}
\usepackage{longtable}
\usepackage{afterpage}
\usepackage[dvipsnames]{xcolor}
\usepackage{xfrac}
\usepackage{rotating}

\newcommand{\NH}{\ensuremath{N_{\mathrm{H}}}\xspace}

\newcommand{\slab}{\xspace{\tt slab}\xspace}

\newcommand{\hot}{\xspace{\tt hot}\xspace}
\newcommand{\delt}{\xspace{\tt delt}\xspace}
\newcommand{\vgau}{\xspace{\tt vgau}\xspace}

\newcommand{\nustar}{{\it NuSTAR}\xspace}
\newcommand{\xmm}{{\it XMM-Newton}\xspace}
\newcommand{\xrism}{{XRISM}\xspace}
\newcommand{\chandra}{{\it Chandra}\xspace}
\newcommand{\swift}{{\it Swift}\xspace}
\newcommand{\hst}{{HST}\xspace}
\newcommand{\nicer}{{\it NICER}\xspace}

\newcommand{\spex}{\xspace{\tt SPEX}\xspace}
\newcommand{\pyccf}{\xspace{\tt pyccf}\xspace}

\newcommand{\ebv}{\xspace{\tt ebv}\xspace}
\newcommand{\spei}{\xspace{\tt spei}\xspace}
\newcommand{\javelin}{\xspace{\tt Javelin}\xspace}
\newcommand{\uvtospex}{\xspace{\tt uvtospex}\xspace}

\DeclareUnicodeCharacter{2212}{-}
\mathchardef\mhyphen="2D

\begin{document}

\title{Delving into the depths of NGC 3783 with XRISM}
\subtitle{VII. Probing the Inner Broad-Line Region with Fe K$\alpha$ Reverberation}

\author{
Keqin Zhao \inst{1}
\and
Jelle S. Kaastra \inst{1,2}
\and
Liyi Gu \inst{2}
\and
Missagh Mehdipour \inst{3}
\and
Elisa Costantini \inst{2,4}
\and
Matteo Guainazzi \inst{5}
\and
Chen Li \inst{1}
\and
Keigo Fukumura \inst{6}
\and
Misaki Mizumoto \inst{7}
\and
Hirofumi Noda \inst{8}
\and
Ehud Behar \inst{9}
\and
Megan E. Eckart \inst{10}
\and
Gal Vardi \inst{9}
\and
Bert Vander Meulen \inst{5}
}

\institute{
Leiden Observatory, Leiden University, PO Box 9513, 2300 RA Leiden, the Netherlands \\ \email{kzhao@strw.leidenuniv.nl}
\and 
SRON Netherlands Institute for Space Research, Niels Bohrweg 4, 2333 CA Leiden, the Netherlands
\and
Department of Astronomy, University of Michigan, MI 48109, USA
\and
Anton Pannekoek Institute for Astronomy, University of Amsterdam, Science Park 904, NL-1098 XH Amsterdam, the Netherlands
\and
ESA European Space Research and Technology Centre (ESTEC), Keplerlaan 1, 2201 AZ, Noordwĳk, the Netherlands
\and
Department of Physics and Astronomy, James Madison University, Harrisonburg, VA 22807, USA
\and
Science Education Research Unit, University of Teacher Education Fukuoka, Munakata, Fukuoka 811-4192, Japan
\and
Astronomical Institute, Tohoku University, 6-3 Aramakiazaaoba, Aoba-ku, Sendai, Miyagi 980-8578, Japan
\and
Department of Physics, Technion, Haifa 32000, Israel
\and
Lawrence Livermore National Laboratory, Livermore, CA, 94550 USA
}
\date{Received October 1, 2026; accepted December 2, 2026}
\abstract
{We investigate the broad-line region (BLR) associated Fe K$\alpha$ emission in NGC 3783 using a 10-day \xrism/Resolve observation obtained in July 2024. The high spectral resolution of Resolve allows the Fe K$\alpha$ complex to be decomposed into narrow, intermediate-width, and broad components, associated with distant circumnuclear material/torus, the BLR, and the inner accretion disc, respectively. We divide the \xrism/Xtend light curve into 19 time-resolved spectra and find $\sim15\%$ variability in the BLR Fe K$\alpha$ component. Cross-correlation with the combined 0.3--10 keV \swift and \xrism light curves yields a time lag $\tau_{\rm ICCF}=1.9^{+0.3}_{-0.2}$ light days by \pyccf, corresponding to $1150^{+220}_{-120}$ r$_\text{g}$, consistent with the independent \javelin result $\tau_{\rm JAVELIN}=1.8^{+0.2}_{-0.4}$ light days. Using the single \xrism light curve, we obtain a less precisely constrained lag of $3.5^{+1.9}_{-1.7}$ light days, statistically consistent with the combined result. The measured radius is comparable to the reverberation radius of the high-ionization He~{\sc ii} BLR and smaller than the Balmer-line-emitting region. The Fe K$\alpha$ velocity width is also comparable to that of contemporaneous C~{\sc iv} emission observed with \hst/COS. These results support the origin of the variable Fe K$\alpha$ emission in the inner, high-ionisation BLR, demonstrating the potential of X-ray reverberation mapping to probe the innermost BLR.}
\authorrunning{K. Zhao et al.}
\titlerunning{Delving into the depths of NGC 3783 with XRISM. VII.}
\maketitle

\nolinenumbers
\section{Introduction}
\label{sect_intro}

The X-ray emission of Seyfert active galactic nuclei (AGN) originates from a compact corona located in the vicinity of the central supermassive black hole (SMBH), where Comptonization of soft accretion-disc photons produces the power-law continuum observed above $\sim$2 keV \citep{Haar93}. A fraction of this primary emission illuminates the surrounding accretion disc, the broad-line region (BLR), and the dusty torus, where it is reprocessed into fluorescent Fe K$\alpha$ emission at a rest-frame energy of 6.4 keV \citep{Geor91,Matt91}. The reprocessing material extends over a wide range of spatial scales, from a few gravitational radii in the inner accretion disc to the parsec-scale torus. Consequently, the observed Fe K$\alpha$ profile can comprise multiple components with different velocity widths and characteristic locations \citep{fabi00,reyn03}. Because the reprocessed Fe K$\alpha$ photons travel an additional path length relative to the directly observed continuum photons, a reverberation time delay is imprinted in their light curves \citep{utt14,bentz21}. Measuring this delay through cross-correlation of the Fe K$\alpha$ and continuum light curves therefore provides a direct probe of the characteristic light-travel distance to the reprocessing material \citep{kara16}. This is analogous to optical/UV reverberation mapping (RM) of the Balmer and resonance lines \citep{Pete93}, but allows the much more compact regions of the AGN central engine to be probed.

The high spectral resolution of \xrism/Resolve provides a new opportunity to decompose the complex Fe K$\alpha$ emission in AGN into physically distinct components. With an energy resolution of approximately 4 eV in the Fe K band, Resolve can distinguish velocity structures that were previously blended in CCD-resolution spectra. Recent \xrism observations of bright, nearby AGN have demonstrated this capability by resolving multiple kinematic components in the Fe K$\alpha$ complex, including the BLR-scale material. In the Seyfert 1.5 galaxy NGC 4151, the 6.4 keV Fe K$\alpha$ emission was resolved into three distinct kinematic components associated with the innermost wall of the torus, the BLR, and an inner accretion disc or disc warp at $r\simeq100 r_{\rm g}$ \citep{X24}. In Mrk 279, the Fe K$\alpha$ profile was decomposed into components associated with the molecular torus, the BLR in $\sim1650 r_{\rm g}$, and the inner accretion disc, demonstrating that Fe K$\alpha$ emission can trace the accretion flow over several orders of magnitude in radius \citep{Miller25a}. In NGC 3783, the 439 ks Resolve spectrum revealed a narrow component with $\mathrm{FWHM}=350\pm50~\mathrm{km s^{-1}}$ and an intermediate-width component with $\mathrm{FWHM}=3510\pm470~\mathrm{km s^{-1}}$; the latter is consistent with an origin in the outer accretion disc and/or BLR \citep{Li26}. More recently, \xrism observations of the Seyfert 2 galaxy NGC 4388 resolved the Fe K$\alpha$ profile into multiple components, including a broad component with a velocity width comparable to that of the optical broad-line emission and an inferred location consistent with the BLR \citep{fuji26}. These observations demonstrate that high-resolution X-ray spectroscopy can isolate Fe K$\alpha$ emission from BLR-scale gas in both unobscured and obscured AGN. Although the velocity width of the Fe K$\alpha$ component can be used to estimate a characteristic radius under the assumption of virialized motion, the line width alone does not uniquely establish the location or physical origin of the emitting gas. Reverberation measurements provide an independent constraint by measuring the light-travel time between the variable X-ray source and the reprocessing material, thereby providing a complementary estimate of its characteristic distance \citep{cacke21,kara16}.

\xrism high resolution spectroscopy with long-term X-ray monitoring have also begun to demonstrate the potential to investigate Fe K$\alpha$ reverberation. In NGC 4151, \citet{miller26} resolved the narrow Fe K$\alpha$ emission into the components associated with the torus and the BLR using \xrism/Resolve. They measured a reverberation lag of $3.5^{+2.8}_{-1.7}$ light days for the BLR component. This measurement provides an important demonstration of the feasibility of probing BLR-scale reprocessing through high-resolution X-ray spectroscopy and timing.

NGC 3783 is an exceptionally favourable target for investigating Fe K$\alpha$ BLR reverberation. It is a nearby bright Seyfert galaxy with a long history of intensive X-ray, ultraviolet, and optical monitoring \citep{Stirpe94,Pet04,Mehd17} and extensive spectroscopic and reverberation studies of its BLR and circumnuclear environment \citep{bentz21,Bentz2021}. The 2024 \xrism observation of NGC 3783 further provides an exceptional temporal data set for this purpose. The Resolve observation was conducted from 18 to 27 July 2024, spanning approximately ten days with a total effective exposure of 439 ks, during which NGC 3783 was particularly bright in the X-ray band \citep{Mehdi25}. This observation formed the core of a large multi-mission campaign, with coordinated observations from \xmm, \nustar, \chandra, \nicer, \swift, and the Hubble Space Telescope/Cosmic Origins Spectrograph (\hst/COS) \citep{Kaas25}. The accompanying Swift observations provide a view of the X-ray variability preceding and during the \xrism campaign, helping to establish the continuum variability pattern before the Resolve observation and to extend the temporal baseline for the cross-correlation analysis. Simultaneous \hst/COS spectroscopy provides an independent view of the UV emission-line spectrum and allows the UV BLR component to be compared with the intermediate-width X-ray Fe K$\alpha$ component \citep{Li26}. Thus, the combination of the long, high-throughput Resolve observation with the preceding and contemporaneous Swift monitoring and simultaneous UV spectroscopy provides both the temporal information required for the analysis of X-ray reverberation and an independent spectroscopic reference for assessing the BLR origin of the Fe K$\alpha$ emission.

These properties make NGC 3783 particularly well suited for X-ray BLR reverberation studies. First, the high spectral resolution of \xrism/Resolve allows the intermediate-width Fe K$\alpha$ component to be separated from the narrow and relativistically broadened emission. Second, the long 439 ks observation provides substantially more continuous temporal coverage than a short snapshot observation, allowing the variability of the individual Fe K$\alpha$ components to be investigated. Third, the accompanying Swift observations provide a broader view of the X-ray variability preceding the \xrism campaign, extending the temporal baseline. Together with the \hst/COS spectrum, these observations also provide complementary information on the X-ray continuum and the UV BLR emission.

In this work, we investigate the temporal variability of the BLR-associated Fe K$\alpha$ emission in NGC 3783 using the 2024 \xrism/Resolve and Swift observations. We measure the time delay between the variable X-ray continuum and the Fe K$\alpha$ emission and compare the resulting characteristic distance with the independently constrained optical/UV BLR measurements. This approach allows us to test whether the intermediate-width Fe K$\alpha$ component is physically associated with the BLR and to provide an independent X-ray constraint on its characteristic scale. The paper is organised as follows. Section \ref{sect_data} describes the observations and data reduction. Section \ref{sect_model} presents the spectral and temporal analyses of the \swift, \xrism, and \hst data, including the measurement of the Fe K$\alpha$ time lag. In Section \ref{sect_discuss}, we discuss our results in the context of previous measurements at different wavelengths and use the combined constraints to estimate the black hole mass. Section \ref{sect_concl} summarises our main conclusions.

\section{Observations and data reduction}
\label{sect_data}

The \xrism, \swift, and \hst data used in this paper were obtained as part of a large multi-wavelength campaign in NGC 3783. The data reduction procedures for the \xrism/Resolve and \hst/COS data are similar to those described in \cite{Kaas25} and \cite{Mehdi25}, respectively. The \xrism/Resolve and Xtend data used here were obtained during a 10-day observation (ObsID 300050010) from 18 to 27 July 2024, covering 149 orbits, with total exposures of 439 ks for Resolve and 372 ks for Xtend, respectively. The \swift/XRT observations with ObsIDs 00037588126--00037588130, 00097373009, and 00037588132--00037588134 were conducted prior to the \xrism observation window, from 9 to 17 July 2024. Data reduction for \swift/XRT observations was performed using the standard \swift/XRT analysis pipeline.

\begin{figure}[!tbp]
\centering
\hspace*{0cm}\resizebox{\hsize}{!}{\includegraphics[angle=0]{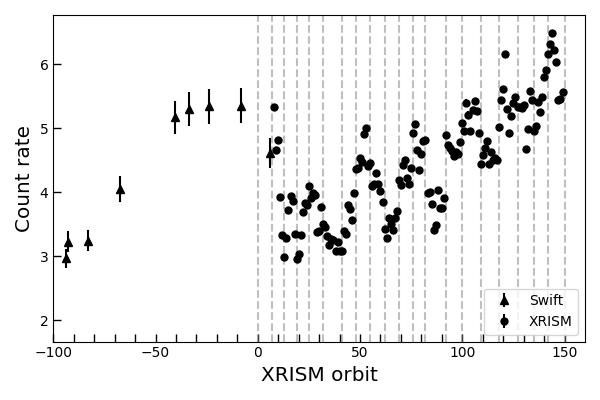}}\vspace{0cm}
\caption{ Light curve of \swift/XRT (triangle) and \xrism/Xtend (circle) in the 0.3--10 keV. The gray dotted line mark the 19 time intervals.}
\label{lc}
\end{figure}

\begin{figure*}[!tbp]
\centering
\hspace*{0cm}\resizebox{1\hsize}{!}{\includegraphics[angle=0]{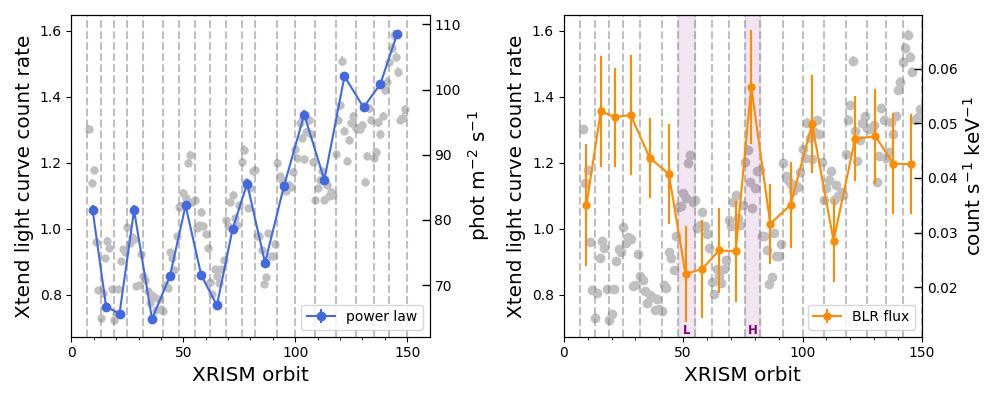}}\vspace{0cm}
\caption{The variation of the power-law continuum and the BLR emission. The scaled \xrism/Xtend light curves show in the background (grey dots). Left panel: The power-law flux of 2--10 keV in photon m$^{-2}$ s$^{-1}$, the error bar is 1\% of the flux smaller than the data points. Right panel: The flux of BLR component of in count s$^{-1}$ keV$^{-1}$ obtained by integrated the Fe K$\alpha$ BLR emission residual from 6.28--6.40 keV. The pink shaded regions show the segments have the lowest and highest Fe K$\alpha$ BLR flux, marked by 'L' and 'H', respectively.}
\label{fig_poandblr}
\end{figure*}

Because the \xrism light curve provides dense temporal sampling, we used one Resolve orbit as the basic time unit and expressed the time intervals of the \swift observations in units of the Resolve orbital timescale. The average duration of a Resolve orbit during the observation was 5747.37 s. Based on the observed variability and the signal-to-noise ratio, we divided the light curve and corresponding spectra into 19 segments. The \swift and \xrism light curves are shown in Fig.~\ref{lc}, with the boundaries of the 19 segments marked by grey dotted lines. We combined the \swift/XRT and \xrism/Xtend light curves following the cross-calibration approach of \citet{cli26}. Using seven simultaneous observations, we performed a linear fit to the 0.3--10 keV count rates of the two instruments, obtaining a multiplicative scaling factor of $3.5\pm0.5$. We apply this factor to match the \swift/XRT count rates to the \xrism/Xtend scale. The \hst/COS observations of NGC 3783 (Program ID: 17273) were conducted on 21 June 2024 over two orbits. We used \uvtospex to convert the COS spectrum into the \spex format.

\begin{table}[!tbp]
\setlength{\extrarowheight}{2pt}
\caption{Summary of the best-fit parameters of the averaged \xrism/resolve spectrum in NGC 3783 \citep{Li26}.}
\label{table_averagevalues}
\centering
\renewcommand{\footnoterule}{}
\begin{tabular}{c l l r }
\hline \hline
Component  & Parameter            & Values	          & Units\\
\hline
Power-law   &  Norm    &  4.34$\pm0.01$   & 10$^\text{51}$ ph s$^{-1}$ keV$^{-1}$      \\
            &  $\Gamma$    &1.80$\pm0.01$     &         \\
            &  flux    &5.78$\pm0.08$     & 10$^\text{-14}$ W m$^{-2}$        \\
\hline
Fe K$\alpha_\text{nar}$ & Norm      & 7.7$\pm0.5$     & 10$^\text{48}$ phs$^\text{−1}$     \\
       & $\sigma$    & 150$\pm20$     & km/s    \\
       & $c$*$z $     & 6$\pm10$     & km/s    \\
        &  flux    &3.70$\pm0.24$     & 10$^\text{-16}$ W m$^{-2}$        \\
\hline
Fe K$\alpha_\text{intm}$ & Norm      & 7.5$\pm0.6$     &  10$^\text{48}$ phs$^\text{−1}$     \\
       & $\sigma$    & 1490$\pm200$     & km/s    \\
       & $c$*$z $     & 210$\pm90$     & km/s    \\
        &  flux    &3.69$\pm0.33$     & 10$^\text{-16}$ W m$^{-2}$        \\
\hline
Fe K$\alpha_\text{brd}$ & Norm      & 3.8$\pm0.2$     & 10$^\text{49}$ phs$^\text{−1}$     \\
       & r$_\text{in}$    & 2.69$^{\text{+0.27}}_{\text{-0.00}}$     & GM/c$^{2}$    \\
       & a    &0.84$^{\text{+0.06}}_{\text{-0.01}}$     &     \\
       &i     & 44.3$\pm0.2$     & deg    \\
        &  flux    &1.60$\pm0.08$     & 10$^\text{-15}$ W m$^{-2}$      \\
\hline
\end{tabular}
\vspace{0.0cm}
\tablefoot{The norm in phs$^{−1}$ of the file model represents the total number of photons.}\\
\end{table}

\section{Spectral modelling and analysis}
\label{sect_model}
The spectral analysis was performed using \spex\ {\tt v3.08.02} \citep{Kaas96,Kaas24} and its latest atomic database. Statistical errors are quoted at the 68\% confidence level unless otherwise stated. The \xrism/Resolve spectra were fitted over the 2.06--10.88 keV energy range. The spectra were first optimally binned using the {\tt obin} task in \spex and then rebinned to $\sim$7.5 eV using the {\tt rbin} task to improve the signal-to-noise ratio. The cosmological redshift was fixed at $z=0.00973$ \citep{Theu98}. Galactic X-ray absorption was accounted for using the {\tt hot} model in \spex, with a column density of $\NH=9.59\times10^{20}~\mathrm{cm}^{-2}$ \citep{Murp96}. The abundances of all model components were fixed to the proto-solar values of \citet{Lod09}.

\begin{figure}[!tbp]
\centering
\hspace*{-0.0cm}\resizebox{1.00\hsize}{!}{\includegraphics[angle=0]{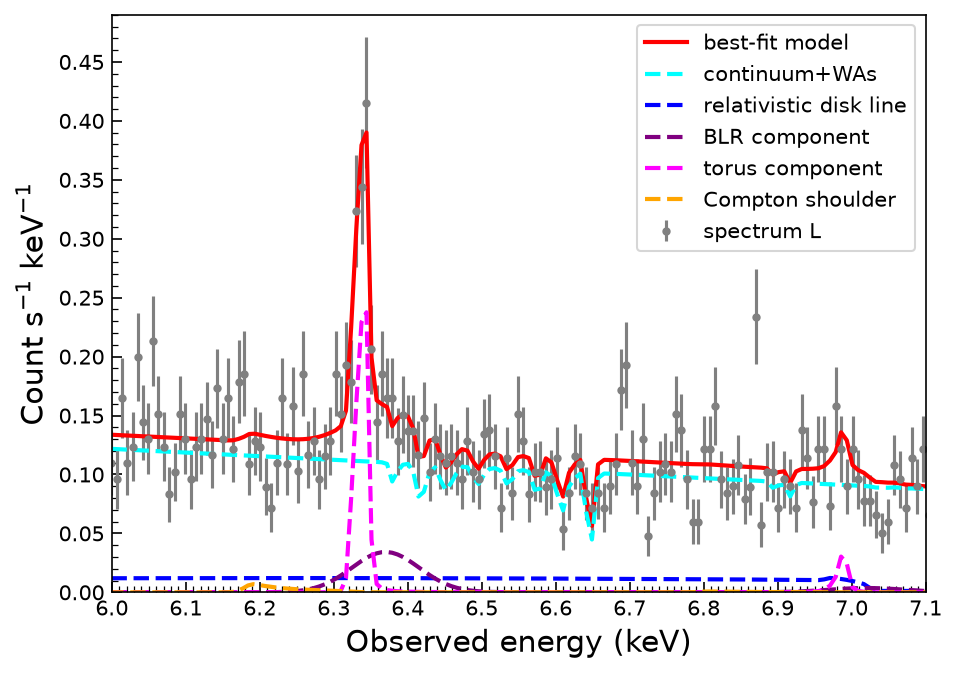}}\vspace{-0.0cm}
\hspace*{-0.0cm}\resizebox{1.00\hsize}{!}{\includegraphics[angle=0]{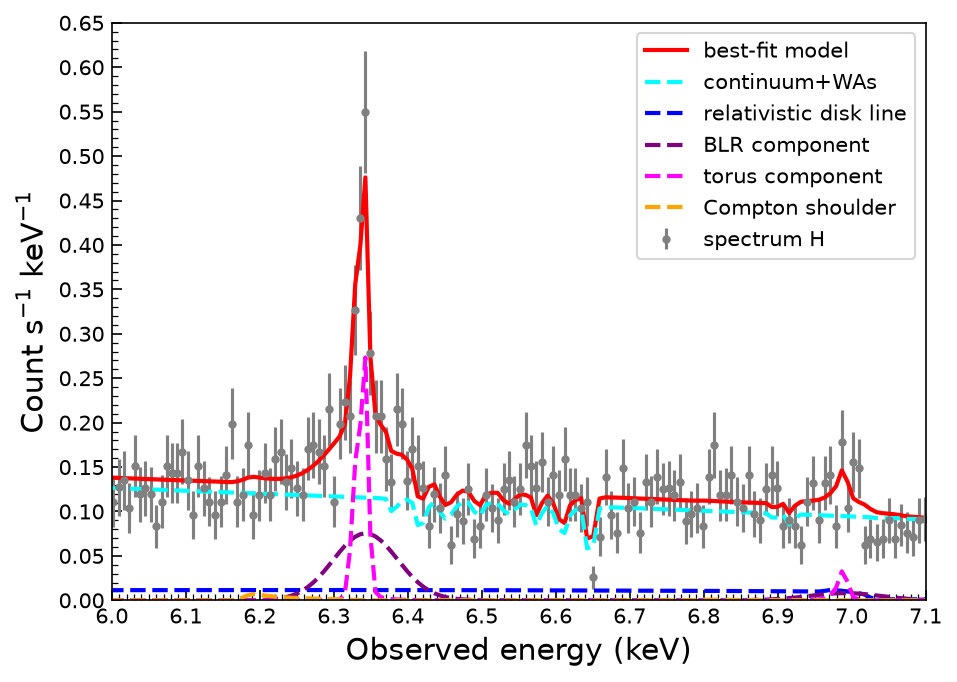}}
\caption{Upper panel: spectrum L, with the lowest Fe K$\alpha$ BLR flux. Lower panel: spectrum H, with the highest Fe K$\alpha$ BLR flux. In both panels, dashed lines show the individual components: the power-law continuum with warm absorbers (cyan), the narrow Fe K$\alpha$ component from the torus (magenta), the Fe K$\alpha$ BLR component (purple), the relativistic disc line (blue), and the Compton shoulder (orange).}
\label{s8s12}
\end{figure}
\subsection{The physical global fit}
\label{sec_global}
To simultaneously interpret the continuum, absorption, and emission features in the spectrum, we adopted the model components described in Sect. 2 of \cite{Li26}: (1) the primary continuum; (2) absorption features produced by the warm absorber (WA); (3) neutral Fe K$\alpha$ emission from the torus; (4) intermediate-width Fe K$\alpha$ emission from the BLR; (5) broad relativistic reflection from the accretion disc; (6) the Compton shoulder; and (7) other neutral and ionized emission lines. The best-fit model to the time-averaged \xrism/Resolve spectrum is shown in Fig. 4 of \cite{Li26}. Here, we summarise the main best-fit parameters and the fluxes of the individual Fe K$\alpha$ components in the time-averaged spectrum in Table~\ref{table_averagevalues}.

In our spectrum fitting, the primary continuum was modelled with a {\tt powerlaw} component, while the WA components were described using \slab models. To investigate the intrinsic variability of the Fe K$\alpha$ BLR component while minimising biases associated with variations in the continuum and the complex warm absorber (WA) structure, we fixed the parameters of all WA components throughout the campaign. The normalisation and photon index of the primary power-law continuum were allowed to vary between segments. For neutral fluorescent emission, we combined the \cite{holzer97} profile into a local model in \spex, including the Fe K$\alpha_1$, Fe K$\alpha_2$, and Fe K$\beta$ lines, all convolved with the same velocity broadening and redshift using \vgau in \spex. We used a \delt line model convolved with \spei to describe the broad relativistic emission feature. The narrow Fe K$\alpha$ emission is attributed to distant material in the torus and is therefore expected to vary on timescales much longer than the 10-day campaign. Indeed, \cite{Scot14} found no significant variation in the narrow Fe K$\alpha$ emission in NGC 3783, using HETG data taken over a 12-year period. Therefore, we fixed the narrow Fe K$\alpha$ component during the present campaign, as substantially longer monitoring would be required to detect its variability \citep{lamer03}. Although the broad relativistic disc reflection contributes only $\sim10\%$ of the flux of the BLR component in the 6.28--6.40 keV band (see Fig. 4 of \citep{Li26}), we allowed its normalisation to vary between segments to account for possible continuum-driven variability. For each time segment, we started from the best-fit time-averaged model and froze all model parameters except those allowed to vary as described above.

In total, in each time segment, the photon index and normalisation of the power-law continuum, the normalization of the relativistic disc line component, and the normalization, width, and centroid energy of the BLR Fe K$\alpha$ component were allowed to vary independently. Fig~\ref{s8s12} shows the best-fit models of the spectra with the highest and lowest BLR fluxes. After obtaining the best-fit model for each time segment, we isolated the BLR contribution by subtracting the best-fit model without the BLR component from the observed spectrum to get the BLR residual. Fig~\ref{fig_trans} (upper panel) shows, as an example, the residuals associated with the Fe K$\alpha$ BLR component in the time-averaged Resolve spectrum. The resulting residual emission in the 6.28--6.40 keV band was integrated to determine the BLR line count rate and its statistical uncertainty. This approach provides a direct estimate of the excess emission associated with the BLR component, while reducing the dependence of the measured count rate on the assumed line profile shape. The resulting continuum and BLR Fe K$\alpha$ flux variations are shown in Fig.~\ref{fig_poandblr}. To measure the pure FWHM of the BLR component without the influence of other components, we refit the BLR residual of the time-averaged spectrum using a simple Gaussian plus a power-law model. The best-fit model shows that the FWHM of the BLR residual is $3970\pm276 \,\mathrm{km\,s^{-1}}$.

\subsection{The UV \ion{C}{iv} profile fit}

The \ion{C}{iv} emission line observed with \hst/COS provides sufficiently high spectral resolution to compare the detailed kinematic properties of the UV BLR with those of the X-ray BLR. We performed a local fit to the \ion{C}{iv} emission-line region. Galactic foreground X-ray absorption was modelled using the \hot model in \spex, with a column density of $\NH=9.59\times10^{20}~\mathrm{cm}^{-2}$ \citep{Murp96}. To correct for Galactic reddening, we used the \ebv model, adopting $E(B-V)=0.107$ \citep{Schl11}.

\begin{figure}[!tbp]
\centering
\hspace*{-0.0cm}\resizebox{1.00\hsize}{!}{\includegraphics[angle=0]{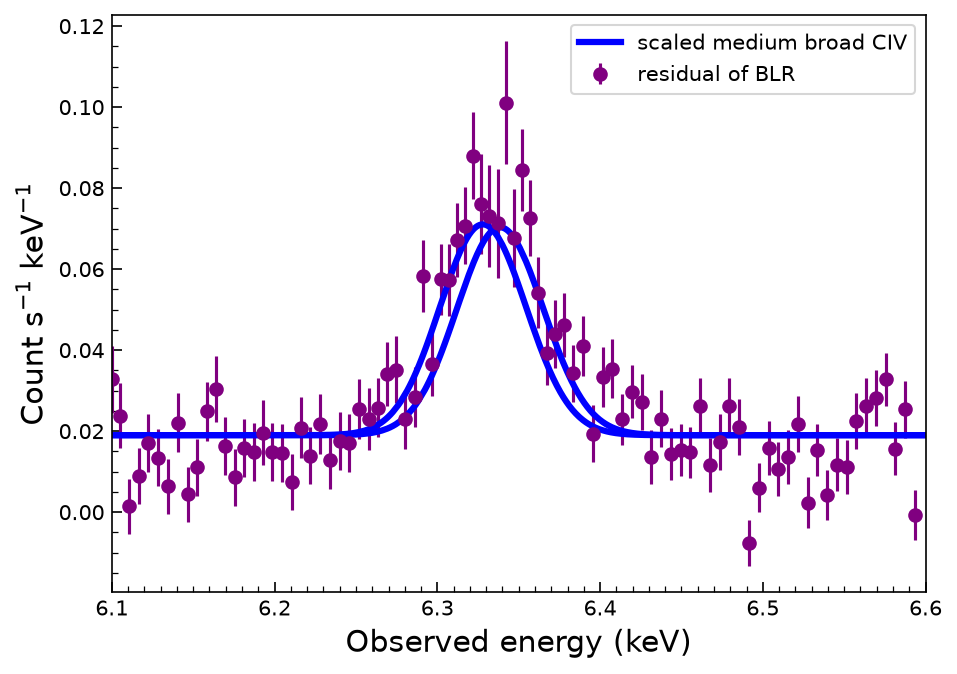}}\vspace{-0.0cm}
\hspace*{-0.3cm}\resizebox{1.05\hsize}{!}{\includegraphics[angle=0]{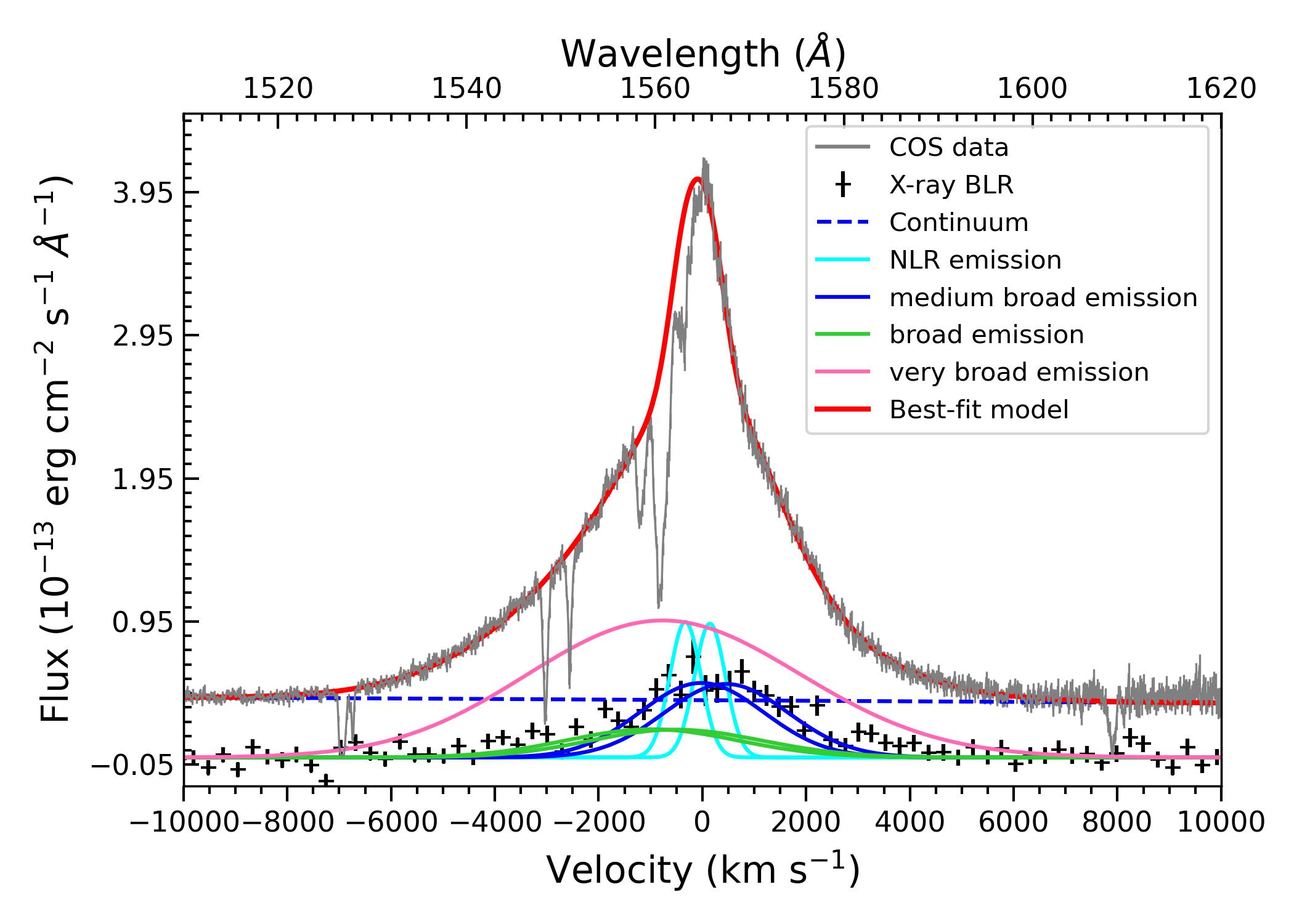}}
\caption{Upper panel: The Fe K$\alpha$ BLR residual from the time-averaged spectrum. The doubled Gaussian line profile is from the \ion{C}{IV} medium broad component (same as the blue solid line in the lower panel). Lower panel: The \ion{C}{iv} emission line from the \hst/COS spectrum (gray solid line) and the best-fit model (red solid line). The blue dotted line represent the continuum. The components with different FWHM are plotted as solid lines in different colours.}
\label{fig_trans}
\end{figure}

To quantitatively characterise the emission-line components present in the COS spectrum, we constructed a model based on the 2001 \hst UV and optical spectra obtained with the Space Telescope Imaging Spectrograph (STIS; \citealt{Wood98}). This choice is motivated by the similar flux and profile of the \ion{C}{iv} emission line in the 2024 COS and 2001 STIS observations. The \ion{C}{iv} emission in the 2001 STIS spectrum was modelled with a power-law continuum and four Gaussian emission components with different FWHMs \citep{Kris19}. We adopted the same component structure for the 2024 COS spectrum, but masked the wavelength ranges on the blue wing of the \ion{C}{iv} emission line (1547.9--1551.4~$\AA$ and 1557.9--1565~$\AA$) to minimise the influence of foreground interstellar absorption and intrinsic UV absorbers. The best-fit model yields a narrow component with $\mathrm{FWHM}\sim741~\mathrm{km\,s^{-1}}$, a medium-broad component with $\mathrm{FWHM}\sim2965~\mathrm{km\,s^{-1}}$, a broad component with $\mathrm{FWHM}\sim4108~\mathrm{km\,s^{-1}}$, and a very broad component with $\mathrm{FWHM}\sim6553~\mathrm{km\,s^{-1}}$. Fig.~\ref{fig_trans} lower panel shows the best-fit model, including the individual \ion{C}{iv} emission components and the underlying continuum.

\subsection{The cross-correlation analysis}

The variability in the 0.3--10 keV continuum light curve is clearly echoed in the BLR Fe K$\alpha$ flux light curve. Fe K$\alpha$ fluorescence is driven primarily by photons above the Fe K absorption threshold at $\sim$7.1 keV. Ideally, continuous hard X-ray coverage from \nustar would therefore provide a more direct tracer of the ionizing continuum relevant for Fe K$\alpha$ reverberation. However, such continuous coverage was not available during the campaign, and we therefore use the full 0.3--10~keV continuum light curve as a tracer. To quantify the time delay ($\tau$) between variations in the continuum and emission-line light curves, which provides an estimate of the characteristic distance to the line-emitting region, we used the interpolated cross-correlation function (ICCF) method \citep{Peterson98}. The ICCF computes the Pearson correlation coefficient, $r$, as a function of time delay, $\tau$. In this work, we employed the \pyccf \citep{pyccf2018} code.

\begin{figure*}
\centering
\hspace*{-0.0cm}\resizebox{1.00\hsize}{!}{\includegraphics[angle=0]{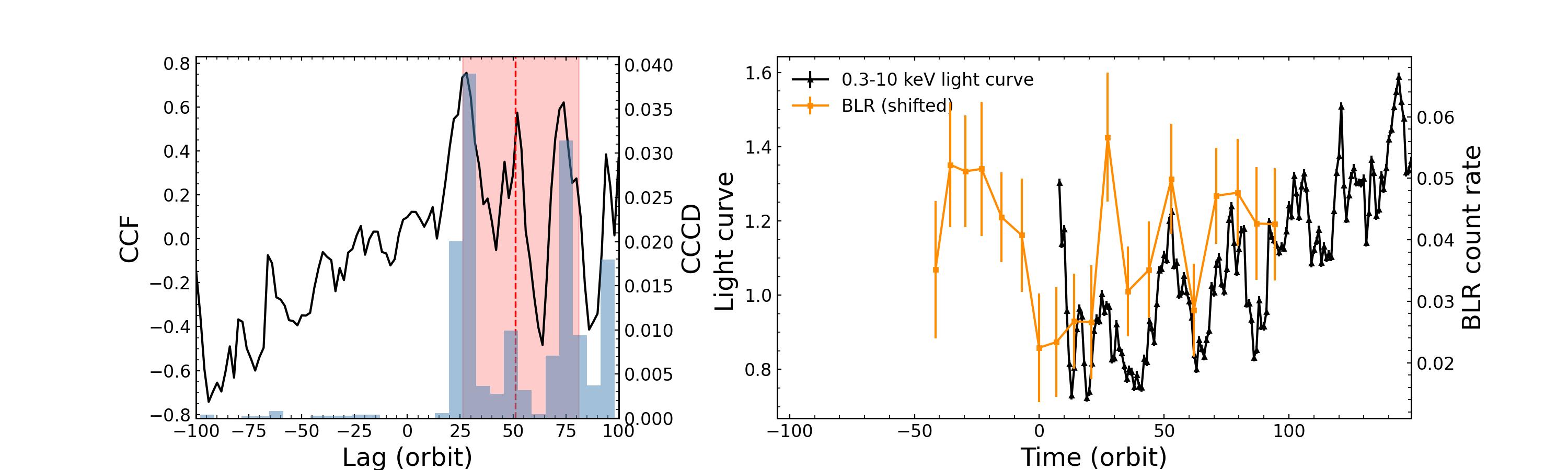}}\vspace{-0.0cm}
\hspace*{-0.0cm}\resizebox{1.00\hsize}{!}{\includegraphics[angle=0]{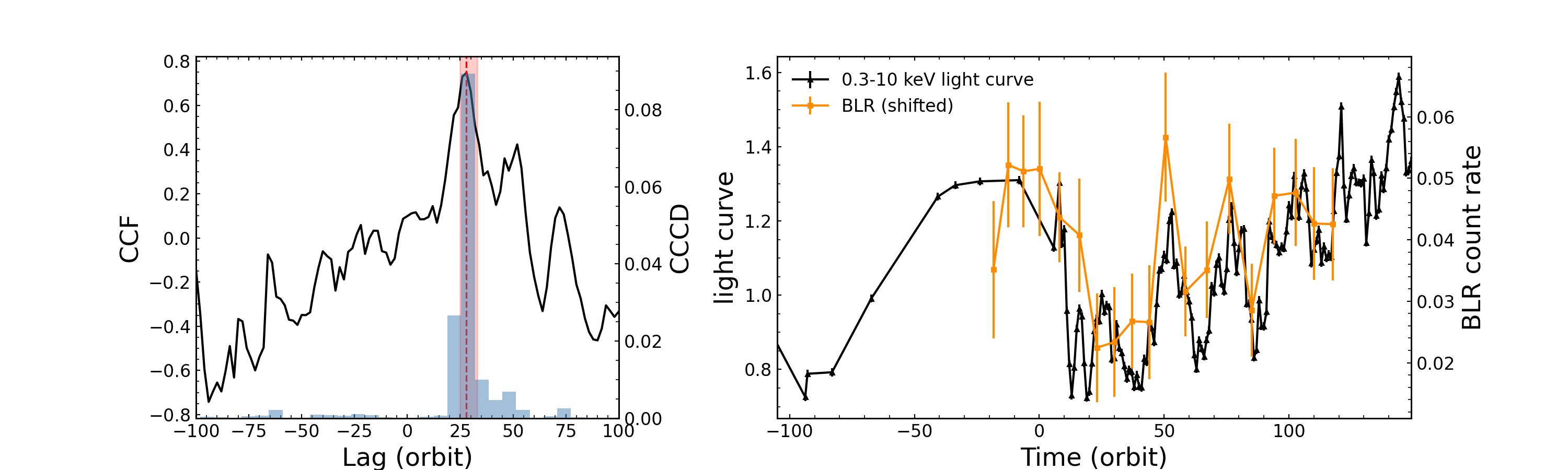}}\vspace{0.0cm}
\vspace{0.0cm}
\caption{Interpolated cross-correlation functions (ICCFs; black solid lines) between the 0.3--10 keV scaled continuum light curve and the Fe K$\alpha$ BLR light curves are shown in the left panels, with the corresponding continuum and BLR light curves shown in the right panels. The upper panels show the results using only the \xrism/Xtend observations, while the lower panels show the results obtained using the combined \swift/XRT and \xrism/Xtend observations. In the left panels, the blue histograms represent the cross-correlation centroid distributions (CCCDs) obtained from 10000 Monte Carlo realizations using flux randomization and random subset sampling. The vertical dashed red lines mark the best-fit centroid lags, and the shaded red regions indicate the corresponding $1\sigma$ confidence intervals. The continuum (black) light curve and BLR Fe K$\alpha$ (orange) light curves are shown in the right panels. the BLR Fe K$\alpha$ light curves are shifted forward by the corresponding best-fit lags of 51.96 and 27.87 orbits for the \xrism-only and combined analyses, respectively.}
\label{ccf}
\end{figure*}

We first conducted reverberation analysis using only \xrism light curve and BLR Fe K$\alpha$ light curve. We searched for time lags within the orbital range of $-100$ to $+100$ orbits. A threshold of $r=0.4$ was adopted to identify significant correlations, corresponding to a 99\% significance level. We estimated the uncertainty on the time lag using Monte Carlo (MC) simulations combining flux randomisation and random subset sampling. We performed 10000 MC iterations to construct the cross-correlation centroid distribution (CCCD). The peak correlation coefficient obtained solely through \xrism analysis is 0.76, and the ICCF centroid lag is $52.0^{+29.0}_{-25.8}$ orbit (3.5$^{+1.9}_{-1.7}$ light days). The upper right panel of Fig.~\ref{ccf} shows the continuum and BLR Fe K$\alpha$ light curves, with the latter shifted by the measured lag. Although they show a relatively strong correlation, the lag is poorly constrained, with a broad lag distribution (Fig.~\ref{ccf} upper left panel) extending over the period covered by the \swift observations. We therefore included the additional \swift monitoring to extend the temporal coverage of the light curve and improve the constraints on the reverberation lag.

We then repeated the ICCF analysis using the combined \swift and \xrism light curve and BLR Fe K$\alpha$ light curve with the same threshold ($r=0.4$) and MC iterations. The lower left panel of Fig.~\ref{ccf} shows the resulting cross-correlation function and the corresponding CCCD. The peak correlation coefficient is $r_{\rm peak}=0.75$. The centroid time lag was measured to be $\tau_{\rm ICCF}=27.9^{+5.2}_{-2.9}~\mathrm{orbits}$ ($1.9^{+0.3}_{-0.2}~\mathrm{days}$). The lower right panel of Fig.~\ref{ccf} shows the continuum and shifted BLR Fe K$\alpha$ light curves. The shifted BLR light curve closely follows the variations in the continuum light curve.

A comparison of the two analyses shows that the single \xrism lag ($52.0^{+29.0}_{-25.8}$ orbits), is consistent with the lag obtained from the combined \swift and \xrism light curves ($27.9^{+5.2}_{-2.9}$ orbits), within the uncertainties. However, the single \xrism analysis yields a broader centroid distribution, indicating that the lag is less well constrained. By adding the \swift monitoring, the temporal coverage of the continuum light curve is extended, resulting in a tightly constrained lag distribution. We therefore adopt the combined \swift and \xrism result as our reverberation lag for the subsequent analysis.

We also constrained the time lag using the \javelin package \citep{zu2011} between the combined \swift and \xrism and BLR Fe K$\alpha$ light curve. \javelin assumes that the emission-line light curve is a scaled, smoothed, and time-shifted version of the driving continuum light curve. The driving continuum is modelled as a damped random walk (DRW), while the response of the emission-line region is described using a top-hat transfer function. The parameters of the model are constrained using Bayesian Markov chain Monte Carlo (MCMC) sampling. The time lag measured by \javelin is
$\tau_{\rm JAVELIN}=27.2^{+2.2}_{-6.1}~\mathrm{orbits}$ ($1.8^{+0.2}_{-0.4}$ light days), which is consistent with the ICCF result.

\section{Discussion}
\label{sect_discuss}
\subsection{Comparison between X-ray BLR and and optical BLR}
In this work, we have investigated the reverberation of the Fe K$\alpha$ BLR emission in NGC 3783 using the 2024 \xrism/Resolve monitoring, complemented by \swift observations. By decomposing the Fe K$\alpha$ emission into individual spectral components and conducting time-resolved spectral analysis, we found significant variability in the Fe K$\alpha$ BLR component and measured a reverberation lag of 1.9$^{+0.3}_{-0.2}$ light days. In the following, we compare the X-ray BLR characteristics with those obtained from optical and ultraviolet reverberation mapping. We discuss the implications for the ionization structure of the BLR. We also use the measured lag and line width to estimate the black hole mass.

The time-averaged \xrism/Resolve spectrum allows the Fe K$\alpha$ emission to be decomposed into narrow, intermediate-width, and broad components, which are attributed to the torus, BLR, and accretion disc, respectively. We divided the ten-day \xrism/Resolve observation into 19 time-resolved spectra based on the rising and declining phases of the X-ray light curve. The resulting variability of the BLR Fe K$\alpha$ emission is shown in the right panel of Fig.~\ref{fig_poandblr}. The flux of the BLR Fe K$\alpha$ component varies by $\sim15\%$ over the observation. We applied the ICCF analysis to the 0.3--10~keV continuum and BLR Fe K$\alpha$ light curves. We measured a time lag of $\tau_{\rm ICCF}=27.9^{+5.2}_{-2.9}~\mathrm{orbits}$, corresponding to $1.9^{+0.3}_{-0.2}$ light days. This lag places the characteristic Fe K$\alpha$ line-emitting region at a light-travel distance of approximately 1.9 light days from the X-ray corona.

Our result is consistent with the recent high-resolution X-ray spectroscopy and reverberation studies of other AGN. In NGC 4151, \cite{Zoghbi19} measured a $\sim3.3$ day lag of the narrow Fe K$\alpha$ emission, while the more recent \xrism observation reported a Fe K$\alpha$ reverberation lag of $\sim3.55$ days \citep{JM26}. In the changing-look AGN NGC 3516, \cite{noda2023} measured a $\sim10$ day Fe K$\alpha$ lag during a faint phase ($L/L_\mathrm{Edd}\sim0.001$), consistent with the independently measured optical BLR scale. Although the black hole masses of NGC 3516 and NGC 3783 are comparable, their substantially different Fe K$\alpha$ lags may reflect differences in the structure and characteristic scale of their BLRs, potentially associated with their distinct accretion states. These observations collectively demonstrate that Fe K$\alpha$ reverberation can probe circumnuclear regions on BLR-like scales. The $\sim1.9$ day lag measured in NGC 3783 extends this picture to a particularly compact, highly ionized region of the BLR.

NGC 3783 has also been extensively studied through optical and UV reverberation mapping. The original International AGN Watch campaign in 1991--1992 measured UV and optical emission-line lags of several light days \citep{Reichert94,Stirpe94}. Subsequently, \cite{onken02} refined the H$\beta$ lag to a centroid value of 10.2 days, consistent with more recent H$\beta$ lag measurements reported by \cite{bentz21,kuhn24} and with the interferometric constraints obtained with GRAVITY \citep{gravity21}. \cite{bentz21} also measured the lags for several other emission lines, including He~{\sc ii}~$\lambda4686$ ($1.95^{+1.02}_{-0.98}$~days), H$\gamma$ ($2.66^{+1.35}_{-1.40}$~days), and H$\delta$ ($3.39^{+1.17}_{-1.29}$~days). These measurements reveal a clear stratification of radial ionization within the BLR, with the high-ionization He~{\sc ii} emitting region located closer to the ionizing source than the lower-ionization Balmer-line-emitting gas. In addition, the IUE monitoring campaign measured a lag of $\sim3.8$~days for the high-ionization \ion{C}{iv}~$\lambda1549$ emission line \citep{Reichert94,onken02}, shorter than the H$\beta$ lag and therefore indicative of a more compact high-ionization BLR component.

Our measured Fe K$\alpha$ BLR time lag of $1.9^{+0.3}_{-0.2}$~days is remarkably close to the He~{\sc ii}~$\lambda4686$ lag and significantly shorter than the H$\beta$ lag measured in NGC 3783. This similarity suggests that the Fe K$\alpha$-emitting gas may be associated with the more compact, high-ionization part of the BLR rather than with the bulk of the lower-ionization Balmer line emitting region. We further compare the FWHM of the BLR Fe K$\alpha$ component with the \ion{C}{iv} emission-line profile measured from the simultaneous \hst/COS spectrum (Fig.~\ref{fig_trans}). The BLR Fe K$\alpha$ component has a velocity width comparable to that of the medium-broad \ion{C}{iv} component (solid blue line), providing the evidence that the two components may arise from gas with similar kinematic properties.

The similar reverberation timescales of the BLR Fe K$\alpha$ and He~{\sc ii} emission, together with the comparable velocity widths of the Fe K$\alpha$ and medium-broad \ion{C}{iv} components, support an association between the X-ray reprocessing region and the compact, high-ionization portion of the BLR. Both BLR Fe K$\alpha$ component and the high-ionization UV emission lines require an intense ionizing radiation field, and their relatively short characteristic timescales suggest that these components originate closer to the central ionizing source than the more extended Balmer-line-emitting gas. Our result therefore places the Fe K$\alpha$ reprocessing region within the optical BLR scale and suggests that it may trace the inner boundary of the high-ionization BLR. The different characteristic lags measured across X-ray, UV, and optical emission lines are consistent with an ionization-stratified BLR, in which higher-ionization emission originates at smaller radii, in agreement with the multi-line BLR geometry inferred from subsequent modelling of NGC 3783 \citep{kuhn24}.

\subsection{Black hole mass estimation}
Using the measured Fe~K$\alpha$ time lag ($\tau \simeq1.9$~days) and line width ($\mathrm{FWHM}=3970~\mathrm{km\,s^{-1}}$), we estimate the black-hole mass using the standard virial relation,
\begin{equation}
M_{\rm BH} = f \frac{R_{\rm BLR}(\Delta V)^2}{G},
\end{equation}
where $R_{\rm BLR}=c\tau$ and $f$ is the virial scale factor, which accounts for the geometry and kinematics of the line-emitting region. Adopting $R_{\rm BLR}=1.9$ light days and $f=4.82$, consistent with the virial factor calibrated for reverberation-mapped AGN by \citet{Batiste17} and adopted in the reverberation analysis of NGC~3783 by \citet{bentz21}, we obtain $M_{\rm BH}\approx2.8\times10^{7}\,M_\odot$.

This X-ray-based virial mass is in good agreement with the independently determined reverberation-mapping mass of NGC~3783 from optical/UV monitoring, $M_{\rm BH}=(2.3$--$3.0)\times10^{7}\,M_\odot$ \citep{onken02,Pet04,bentz21}. The consistency between the X-ray-derived virial mass and the well-established optical/UV RM mass provides strong evidence that the Fe~K$\alpha$-emitting gas is gravitationally bound to the same central black hole that governs the kinematics of the optical/UV BLR. It also suggests that the measured Fe~K$\alpha$ velocity is broadly consistent with virialized motion, rather than being dominated by an outflow/disc wind. 

This interpretation is further supported by a same-epoch comparison with the simultaneous \hst UV spectroscopy. The FWHM of the C~{\sc iv} measured during our X-ray monitoring campaign is consistent with the measured Fe~K$\alpha$ FWHM within the uncertainties. Because the two line widths are measured at approximately the same epoch, this comparison is less affected by possible secular changes in the BLR structure or by the ``BLR breathing'' effect \citep{Bentz13}.

Taken together, the consistency in reverberation radius, velocity width, and virial mass between the Fe~K$\alpha$ emission and the high-ionization UV/optical BLR tracers, particularly C~{\sc iv} and He~{\sc ii}, indicates that the X-ray reprocessing region is located on a radial scale comparable to the inner, high-ionization portion of the BLR. The BLR of NGC~3783 already shows evidence for radial ionization stratification, with the higher-ionization He~{\sc ii}-emitting gas responding on shorter timescales than the lower-ionization Balmer-line-emitting gas \citep{onken02,bentz21}. Our Fe~K$\alpha$ reverberation measurement extends this observed radial sequence into the X-ray band, placing the X-ray reprocessing gas at a characteristic radius comparable to that of the high-ionization BLR. The result demonstrates that reverberation mapping can be extended from the traditional UV and optical emission lines to fluorescent X-ray emission, providing an additional probe of the radial structure and kinematics of the inner BLR.

\section{Conclusions}
\label{sect_concl}

We have investigated the variability and reverberation of the BLR-associated Fe K$\alpha$ emission in NGC~3783 using the 10-day \xrism/Resolve observation obtained in July 2024, together with the accompanying \swift and \hst/COS observations. Our main conclusions are as follows:

\begin{enumerate}
\item The Resolve observation allows the Fe K$\alpha$ complex to be decomposed into narrow, intermediate-width, and broad components. The intermediate-width BLR component varies by $\sim15\%$ during the campaign.

\item Cross-correlation with the 0.3--10~keV \xrism and \swift light curves give a Fe K$\alpha$ lag of $\tau_{\rm ICCF}=1.9^{+0.3}_{-0.2}$ light days ($1150^{+220}_{-120}$ r$_\text{g}$), consistent with the independent \javelin measurement ({$\tau_{\rm JAVELIN}=1.8^{+0.2}_{-0.4}$} light days). Using the single \xrism light curve, we obtain a longer but less precisely constrained lag of $3.5^{+1.9}_{-1.7}$ light days. The two ICCF measurements are statistically consistent within their uncertainties, while the inclusion of \swift data provides a tighter constraint on the reverberation lag. The combined result places the Fe K$\alpha$-emitting gas on a radial scale comparable to the inner, high-ionization BLR.

\item The Fe K$\alpha$ velocity width is comparable to that of the contemporaneous C~{\sc iv} emission measured with \hst/COS, while the inferred virial mass is consistent with independent optical/UV reverberation measurements. Our measurement extends the observed ionization-stratified BLR structure of NGC~3783 into the X-ray band, demonstrating that high-resolution X-ray spectroscopy combined with reverberation mapping can probe the innermost BLR.
\end{enumerate}

\begin{acknowledgements}

We thank the anonymous referee for the valuable suggestions that helped to improve this paper. K. Zhao acknowledges support from the Chinese Scholarship Council (CSC) and Leiden University/Leiden Observatory, as well as SRON. SRON is financially supported by NWO, the Netherlands Organisation for Scientific Research. Part of this work was supported by JSPS KAKENHI Grant Number JP26K17197 and Yamada Science Foundation. E.B. and G.V. are supported by The Israel Science Foundation (grant No. 2617/25). Part of this work was performed under the auspices of the U.S. Department of Energy by Lawrence Livermore National Laboratory under Contract DE-AC52-07NA27344.

\end{acknowledgements}

\bibliographystyle{aa}
\bibliography{references}
\end{document}